\documentclass[aps,prd,twocolumn,10pt,superscriptaddress,nofootinbib,floatfix]{revtex4-2}

\usepackage{amsmath,amsthm,amssymb}
\usepackage{graphicx}

\usepackage[colorlinks=true,
            citecolor=blue,
            anchorcolor=red,
            menucolor=red,
            linkcolor=red,
            filecolor=red,
            runcolor=red,
            urlcolor=blue,
            frenchlinks=false]{hyperref}

\usepackage{orcidlink}

\graphicspath{{Figures/}}
\newcommand{\hainanu}{\affiliation{School of Physics and Optoelectronic Engineering, Hainan University, Haikou 570228, China}}
\newcommand{\njnu}{\affiliation{Department of Physics and Technology, Nanjing Normal University, Nanjing 210023, China}}

\begin{document}
\title{Decays of glueball within constituent gluon model}

\author{Ri-Qing Qian\orcidlink{0000-0002-5352-1243}}\email{qianrq@hainanu.edu.cn}
\hainanu
\author{Qi Huang}\email{06289@njnu.edu.cn}
\njnu

\begin{abstract}
Glueballs are an important prediction of quantum chromodynamics, and their existence provides direct proof of the non-Abelian nature of QCD. 
However, the experimental identification of glueballs is elusive due to the limited knowledge of their properties, especially their decay properties. 
In this work, we investigate the two-meson decays of pure $(0,2)^{++}$ and $0^{-+}$ glueballs within a QCD inspired constituent model, where each transverse constituent gluon splits into a $q\bar{q}$ pair through the quark-gluon vertex. 
We predict the relative branching fractions of open meson-pair channels: $0^{++}$ decays are dominated by $K\bar{K}$ and $\pi\pi$, $2^{++}$ decays by vector-vector and $a_0(980)a_2(1320)$, and $0^{-+}$ decays are dominated by $S+P$-wave pairs (such as $K^*\bar{K}_1+\mathrm{c.c.}$, $\rho\,b_1(1235)$ and $\phi\,h_1(1415)$) while two-$S$-wave channels are forbidden or strongly suppressed.
These results may help identify glueball states in future experiments.
\end{abstract}

\date{\today}
\maketitle

\section{Introduction}

Glueballs are unique predictions of quantum chromodynamics (QCD), arising directly from the non-Abelian self-interaction of gluons.
Although glueballs were proposed decades ago, their unambiguous experimental identification remains elusive.
Famous scalar glueball candidates are the isoscalar mesons $f_0(1500)$ and $f_0(1710)$, whose masses lie close to the lattice QCD predictions for the lightest $0^{++}$ glueball~\cite{Bali:1993fb,Morningstar:1999rf,Chen:2005mg} and which, together with $f_0(1370)$, overpopulate the scalar quarkonium in this region.
These three states are commonly interpreted as mixtures of the scalar glueball with the $n\bar n$ and $s\bar s$ quarkonia: while $f_0(1370)$ is widely regarded as predominantly $n\bar n$, it remains debated whether $f_0(1500)$ or $f_0(1710)$ carries the dominant glueball component~\cite{Amsler:1995tu,Amsler:1995td,Close:1996sv,Sexton:1995kd,Cheng:2015iaa}.

More recently, the pseudoscalar resonance $X(2370)$, whose spin-parity quantum numbers were determined to be $J^{PC}=0^{-+}$~\cite{BESIII:2023wfi}, has been proposed to contain a dominant $0^{-+}$ glueball component~\cite{BESIII:2026mvn}.
Produced in the gluon-rich radiative decays of $J/\psi$, the $X(2370)$ has been observed in several three-pseudoscalar final states, including $\pi\pi\eta'$~\cite{BESIII:2010gmv}, $K\bar K\eta'$~\cite{BESIII:2019wkp}, $K\bar K\pi$~\cite{BESIII:2026rzt}, and $\pi\pi\eta$~\cite{BESIII:2026rzt}, exhibiting a flavor-blind decay pattern.
In addition, the observed suppression of $X(2370)\to K\bar K^*$~\cite{BESIII:2026mvn} further supports a flavor-singlet configuration~\cite{Lipkin:1981ak,Lipkin:1981uc}.
While these flavor-singlet features are striking, establishing the $X(2370)$ unambiguously as a pseudoscalar glueball still requires further theoretical and experimental scrutiny~\cite{Ben:2026afy,Dong:2026smv,Peng:2026yol}.

Clearly, identifying a glueball unambiguously in experiment is extremely challenging without a solid understanding of its decay pattern, even if a physical candidate appears to be a nearly pure glueball with minimal quarkonium mixing for some reason.
Yet explicit theoretical studies of glueball strong decays remain scarce~\cite{Sexton:1995kd,Strohmeier-Presicek:1999tzm,Eshraim:2012jv,Tan:2026crv}.
This is particularly the case for the pseudoscalar glueball, for which existing calculations include effective chiral Lagrangians~\cite{Eshraim:2012jv} and a simple Fierz transformation method~\cite{Tan:2026crv}.
A microscopic treatment grounded directly in the underlying QCD quark-gluon interaction is therefore highly desirable to deepen our understanding of glueball decay dynamics, which is the goal of the present work.

In this work, we investigate the two-meson strong decays of pure $0^{++}$, $2^{++}$, and $0^{-+}$ two-gluon glueballs within a constituent gluon model, where each constituent gluon splits into a quark-antiquark pair through the perturbative QCD quark-gluon vertex and the resulting quarks recombine into two color-singlet mesons.
We evaluate the relative branching fractions and total two-body widths of open meson-pair channels, providing concrete experimental signatures for identifying these glueball states.

The remainder of this paper is organized as follows.
In Sec.~\ref{sec:decay-model}, we formulate the constituent-gluon decay model and discuss its nonrelativistic behavior.
In Sec.~\ref{sec:wavefunction}, we construct the transverse two-gluon wave functions for the $0^{++}$, $2^{++}$, and $0^{-+}$ glueballs.
The numerical results and phenomenological implications are presented and discussed in Sec.~\ref{sec:results}, followed by a brief summary in Sec.~\ref{sec:summary}.

\section{The decay model}\label{sec:decay-model}

In the constituent gluon picture, a glueball is modeled as a bound state of constituent gluons.
A two-gluon glueball carries positive charge-conjugation parity ($C=+1$).
According to lattice QCD calculations~\cite{Bali:1993fb,Morningstar:1999rf,Chen:2005mg,Gregory:2012hu}, the lowest three glueball states have quantum numbers $J^{PC}=0^{++}$, $2^{++}$, and $0^{-+}$, while $J=1$ two-gluon states are forbidden by the Landau--Yang theorem~\cite{Landau:1948kw,Yang:1950rg}.
In this work, we focus on the decays of these lowest three glueball states, treating them as two-gluon bound states.

\begin{figure}[htbp]
\centering
\includegraphics[width=0.46\columnwidth]{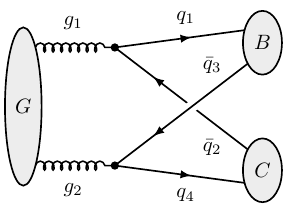}
\caption{Leading $\mathcal{O}(\alpha_s)$ two-meson decay mechanism of a two-gluon glueball $G(g\bar{g}) \to B(q_1\bar{q}_3)+C(q_4\bar{q}_2)$ via two quark-gluon vertices ($gg\to q\bar{q}q\bar{q}$).}
\label{fig:two-vertex-amplitudes}
\end{figure}

At leading order $\mathcal{O}(\alpha_s)$ in the decay amplitude, the direct decay of a two-gluon glueball into two conventional mesons proceeds via two quark-gluon vertices, as illustrated in Fig.~\ref{fig:two-vertex-amplitudes}: each constituent gluon splits into a quark-antiquark pair ($gg\to q\bar{q}q\bar{q}$), and the resulting quarks and antiquarks recombine into two color-singlet mesons $B(q_1\bar{q}_3)$ and $C(q_4\bar{q}_2)$.
Below we formulate this two-meson decay mechanism within the constituent-gluon model.

\subsection{The decay amplitude}
A two-gluon glueball state can be constructed in terms of its momentum-space wave function as
\begin{align}
  |G;\boldsymbol{P},{J,M} \rangle &= \int d^3k_1 d^3k_2 \,\delta^{(3)}(\boldsymbol{k}_1+\boldsymbol{k}_2 - \boldsymbol{P})\, 
  \frac{\delta_{ab}}{\sqrt{8}} \nonumber\\
  &\quad\times \mathcal{G}^{JM}_{\lambda_1,\lambda_2}(\boldsymbol{k})
  a^\dagger_{\boldsymbol{k}_1,a,\lambda_1} a^\dagger_{\boldsymbol{k}_2,b,\lambda_2} \,|0\rangle ,
\end{align}
where $\boldsymbol{k}=(\boldsymbol{k}_1-\boldsymbol{k}_2)/2$ is the relative momentum of the two gluons, $\mathcal{G}^{JM}_{\lambda_1,\lambda_2}(\boldsymbol{k})$ is the spin-spatial wave function of the glueball (whose explicit form will be specified in Sec.~\ref{sec:wavefunction}), and $\delta_{ab}/\sqrt{8}$ is the color-singlet wave function.
Similarly, a meson state is written as
\begin{align}
  |B;\boldsymbol{P},{J,M} \rangle &= \int d^3p_1 d^3p_2 \,\delta^{(3)}(\boldsymbol{p}_1+\boldsymbol{p}_2 - \boldsymbol{P})\, \frac{\delta_{ij}}{\sqrt{3}} \mathcal{F}^{B}_{f_1,f_2} \nonumber\\
  &\quad \times \Psi^{B,M}_{s_1,s_2}(\boldsymbol{q})
   b^\dagger_{\boldsymbol{p}_1,i,{s_1},f_1} d^\dagger_{\boldsymbol{p}_2,j,{s_2},f_2} \,|0\rangle ,
\end{align}
where $\mathcal{F}^{B}_{f_1,f_2}$ is the flavor wave function and the spin-spatial wave function $\Psi^{B,M}_{s_1,s_2}(\boldsymbol{q})$ depends on the relative momentum $\boldsymbol q=(m_2\boldsymbol p_1-m_1\boldsymbol p_2)/(m_1+m_2)$.
For a meson in a $^{2S+1}L_J$ state, the spin-spatial wave function takes the form
\begin{equation}
\begin{aligned}
  \Psi_{s_1,s_2}^M(\boldsymbol{q})
  &= \phi_{L m_L}(\boldsymbol{q})
  \langle L m_L; S m_S | J M \rangle \langle \tfrac{1}{2} s_1; \tfrac{1}{2} s_2 | S m_S \rangle ,
\end{aligned}
\end{equation}
where $\phi_{L m_L}(\boldsymbol{q})$ is its spatial wave function in momentum space.
Both the glueball and meson states are normalized as
\begin{equation}
  \langle \boldsymbol{P},\,J,M| \boldsymbol{P}',\,J,M'\rangle = \delta^{(3)}(\boldsymbol{P}-\boldsymbol{P}') \delta_{MM'} \,.
\end{equation}

For the two-body decay $G\to BC$ into mesons $B$ and $C$, the transition amplitude $\mathcal{M}$ is defined by
\begin{equation}
 \langle BC|S-1|G\rangle
 =-i(2\pi)\delta^{(4)}(P_B+P_C-P_G)\mathcal M,
 \label{eq:amp_def}
\end{equation}
and the corresponding partial decay width is given by
\begin{equation}
 \Gamma=\frac{1}{\mathcal{S}}\frac{8\pi^2 P E_BE_C}{m_G(2J_G+1)}
 \sum_{M_G,M_B,M_C}|\mathcal M^{M_GM_BM_C}|^2,
\end{equation}
where $\mathcal{S}=2$ for identical final-state mesons and $\mathcal{S}=1$ otherwise.

The $S$-matrix is generated by the QCD quark-gluon interaction, whose interaction Hamiltonian density is
\begin{equation}
  \mathcal{H}_{I} = g_s \bar{\psi} \gamma^\mu t^a \psi A_\mu^a \,.
\end{equation}
In standard canonical quantization, the leading two-vertex contribution to $S$ matrix is
\begin{equation}
  S-1=T \left[\frac{(-i)^2}{2!} \left(\int d^4x\, \mathcal{H}_I\right)^2\right] + \cdots,
\end{equation}
where only terms that annihilate two gluons and create two $q\bar{q}$ pairs are relevant.
With the field conventions in Appendix~\ref{app:field-conventions}, the integrated interaction Hamiltonian expands as
\begin{align}
  \int d^4x\,\mathcal H_I
  &= g_s \int
  \frac{d^3p\,d^3p'\,d^3k}{(2\pi)^{9/2}}
  \frac{(2\pi)^4\delta^{(4)}(p+p'-k)}
  {\sqrt{2E_p}\sqrt{2E_{p'}}\sqrt{2\omega_k}} \nonumber\\
  &\quad\times\bar u^s(p)\gamma_\mu t^a_{ij}v^{s'}(p')e^\mu_\lambda\,
  b^\dagger_{\boldsymbol p,s,i}d^\dagger_{\boldsymbol p',s',j}
  a_{\boldsymbol k,\lambda,a}.
\end{align}
Here $\lambda=-1,0,1$ labels fixed-axis spherical components, $e^\mu_\lambda=(0,\boldsymbol e_\lambda)$, with $\boldsymbol e_0=\hat{\boldsymbol z}$ and $\boldsymbol e_{\pm1}=\mp(\hat{\boldsymbol x}\pm i\hat{\boldsymbol y})/\sqrt2$, and repeated color, Lorentz, and spin indices are summed.
Using the explicit Dirac spinors in Appendix~\ref{app:field-conventions}, we find
\begin{align}
  V^\lambda_{ss'}(\boldsymbol{p},\boldsymbol{p}')&\equiv\frac{1}{\sqrt{2E_p}\sqrt{2E_{p'}}} \bar{u}^s(p) \gamma_\mu  v^{s'}(p') e^\mu_{\lambda} \nonumber \\
  &=-\sqrt{\frac{E_p+m}{2E_p}}\sqrt{\frac{E_{p'}+m}{2E_{p'}}} \chi_s^\dagger \boldsymbol{\sigma}\tilde{\chi}_{s'}\cdot \boldsymbol{e}_\lambda \nonumber\\
  &\quad - \frac{\chi_s^\dagger (\boldsymbol{\sigma}\cdot\boldsymbol{p}) (\boldsymbol{\sigma}\cdot\boldsymbol{e}_\lambda) (\boldsymbol{\sigma}\cdot\boldsymbol{p}')  \tilde{\chi}_{s'}}{\sqrt{2E_p 2E_{p'}(E_p+m)(E_{p'}+m)}},\label{eq:vertex}
\end{align}
where $\tilde{\chi}_{s'}=-i\sigma_2\chi_{s'}^*$ is the antiquark spinor.

Combining these definitions and factoring out overall energy-momentum conservation in Eq.~\eqref{eq:amp_def} (see Appendix~\ref{app:field-conventions} for details), we obtain the decay amplitude for $G\to BC$ as
\begin{widetext}
\begin{equation}
\begin{aligned}
  \mathcal{M}^{M_G,M_B,M_C}(\boldsymbol P)
  =& \frac{i g_s^2}{(2\pi)^2}\frac{\sqrt2}{3}
  \int d^3q_B\,d^3q_C\,
  \frac{1}{2}\bigl[\delta(E_1+E_2-\omega_1)+\delta(E_3+E_4-\omega_2)\bigr]
  \frac{V^{\lambda_1}_{s_1s_2}(\boldsymbol{p}_1,\boldsymbol{p}_2)V^{\lambda_2}_{s_4s_3}(\boldsymbol{p}_4,\boldsymbol{p}_3)}{\sqrt{2\omega_1(\boldsymbol k)}\sqrt{2\omega_2(-\boldsymbol k)}} \\
  &\times\mathcal F^{B}_{f_1,f_3}\mathcal F^{C}_{f_3,f_1}\,
  \left[\mathcal G^{J_G M_G}_{\lambda_1,\lambda_2}(\boldsymbol k)+\mathcal G^{J_G M_G}_{\lambda_2,\lambda_1}(-\boldsymbol k)\right]
  \Psi^{B,M_B}_{s_1,s_3}(\boldsymbol q_B)^* \Psi^{C,M_C}_{s_4,s_2}(\boldsymbol q_C)^*,
\end{aligned}\label{eq:decay_amp}
\end{equation}
\end{widetext}
where $\boldsymbol{P}$ is the momentum of meson $B$ in the glueball rest frame, $\boldsymbol{k}=\boldsymbol{q}_B-\boldsymbol{q}_C$, $\sqrt{2}/3$ is the color factor, and repeated flavor, spin, and polarization indices are summed.
Because the decay proceeds through two quark-gluon vertices, one internal energy $\delta$ function remains after factoring out overall energy conservation; this is also required by dimensional analysis, ensuring that $\mathcal{M}$ carries mass dimension $-1/2$ as defined in Eq.~\eqref{eq:amp_def}.
Adopting the symmetrized energy $\delta$ function treats the two vertices on an equal footing and preserves exact charge-conjugation and $G$-parity symmetry of the amplitude.
Likewise, the glueball spin-spatial wave function enters in a symmetrized form owing to the Bose exchange symmetry of the identical-gluon system.

\subsection{Selection rules in the nonrelativistic limit}
It is interesting to see the behavior of the decay amplitude in the nonrelativistic limit of the $g\to q\bar q$ vertex, in which case direct evaluation gives
\begin{equation}
 V^{\lambda}_{s,s'}(\boldsymbol{p},\boldsymbol{p}')\approx -\chi_s^\dagger\boldsymbol\sigma\tilde\chi_{s'}\cdot\boldsymbol e_\lambda
 =\sqrt2\langle\tfrac12s;\tfrac12s'|1\lambda\rangle.
\label{eq:fixed-axis-vertex-spin}
\end{equation}
Thus, the quark-antiquark pair is created in a $^3S_1$ spin-triplet state in the nonrelativistic limit, as expected from the $J^{PC}=1^{--}$ quantum numbers of the gluon.
Using this nonrelativistic vertex, there are selection rules for glueball decays due to the $^3S_1$ quantum numbers of the vertices and the Bose symmetry of the glueball state, in addition to constraints from the usual parity, angular momentum conservation, and $C/G$ parity.
We have the two selection rules in the nonrelativistic limit: 
(i) The amplitude vanishes when $P_G(-1)^{S_B+S_C}=-1$ with $P_G$ the parity of the glueball; 
(ii) A negative-parity glueball has vanishing amplitude into two $S$-wave mesons with identical spatial wave functions.

The first selection rule follows immediately from the spin-polarization structure of Eq.~\eqref{eq:decay_amp}, which contains the contraction of two tensors,
\begin{equation}
\begin{aligned}
  \mathcal{H}_{\lambda,\tau}(\boldsymbol{k}) &\equiv \mathcal G^{J_GM_G}_{\lambda\tau}(\boldsymbol k) +\mathcal G^{J_GM_G}_{\tau\lambda}(-\boldsymbol k), \\
  T^{\lambda,\tau} &\equiv V^{\lambda}_{s_1s_2}V^{\tau}_{s_4s_3} \langle \tfrac12 s_1;\tfrac12 s_3|S_B m_B \rangle \langle\tfrac12s_4;\tfrac12s_2|S_Cm_C\rangle , \nonumber
\end{aligned}
\end{equation}
where the Clebsch--Gordan coefficients come from the spin parts of $\Psi^{B}$ and $\Psi^C$.
These tensors satisfy the exchange symmetries $\mathcal H_{\tau\lambda}(\boldsymbol k)=\mathcal H_{\lambda\tau}(-\boldsymbol k)=P_G\mathcal H_{\lambda\tau}(\boldsymbol k)$ and $T^{\tau\lambda}=(-1)^{S_B+S_C}T^{\lambda\tau}$.
Consequently,
\begin{equation}
  \begin{aligned}
  \mathcal H_{\lambda_1\lambda_2}T^{\lambda_1\lambda_2}
 &=P_G(-1)^{S_B+S_C} \mathcal H_{\lambda_2\lambda_1}T^{\lambda_2\lambda_1} \\
 &=P_G(-1)^{S_B+S_C} \mathcal H_{\lambda_1\lambda_2}T^{\lambda_1\lambda_2},
  \end{aligned}
\end{equation}
which immediately yields selection rule~(i).
The second selection rule follows by interchanging the integration variables $\boldsymbol{q}_B \leftrightarrow \boldsymbol{q}_C$ in Eq.~\eqref{eq:decay_amp}.
When the two $S$-wave mesons share identical spatial wave functions, $\Psi^B(\boldsymbol{q})=\Psi^C(\boldsymbol{q})$, interchanging $\boldsymbol{q}_B$ and $\boldsymbol{q}_C$ reverses $\boldsymbol{k}=\boldsymbol{q}_B-\boldsymbol{q}_C\to-\boldsymbol{k}$ and produces only an overall factor of $P_G$ from the glueball wave function.
Hence negative-parity glueballs ($P_G=-1$) have strictly vanishing decay amplitudes into two $S$-wave mesons with identical spatial wave functions.

Another interesting feature of the nonrelativistic $^3S_1$ vertex is that it is purely spin-dependent, so the total spin of the four quarks is conserved separately from the total orbital angular momentum  ($\boldsymbol{L}_G = \boldsymbol{L}_B + \boldsymbol{L}_C + \boldsymbol{L}_{BC}$).
This makes it meaningful to track how the initial orbital angular momentum $L_G$ is distributed among the internal meson orbits ($L_B, L_C$) and the inter-meson relative orbit ($L_{BC}$).
In general, the initial orbital angular momentum $L_G$ can be transferred into any of the two final orbital angular momenta $L_B$, $L_C$ directly.
By contrast, transferring $L_G$ into $L_{BC}$ relies on the final spatial overlap to induce a directional preference of $\boldsymbol R_{BC}$ relative to the two-gluon separation $\boldsymbol r_G$ so that its angular distribution has a substantial overlap with that of the initial glueball, which makes the transfer of $L_G$ into $L_{BC}$ suppressed. The selection rule (ii) can be understood as a special case of this suppression, where the two $S$-wave mesons have identical spatial wave functions and thus no directional preference of $\boldsymbol R_{BC}$ relative to $\boldsymbol r_G$.

Though these nice features of the nonrelativistic $^3S_1$ vertex are lost in the full vertex case in Eq.~\eqref{eq:vertex}, the nonrelativistic limit still provides a direct and intuitive picture of the decay dynamics, as we will see in Sec.~\ref{sec:results}.


\section{Glueball wave functions}\label{sec:wavefunction}
To obtain explicit decay widths, we need the wave function of a glueball treated as a bound state of two constituent gluons.
Although such wave functions could in principle be obtained from a constituent-gluon potential model, dynamical potential models for glueballs are not yet firmly established~\cite{Barnes:1981ac,Cornwall:1982zn,Szczepaniak:1995cw,Brau:2004xw,Szczepaniak:2003mr,Mathieu:2008bf}.
Here, we therefore construct the two-gluon wave functions from symmetry constraints together with simple phenomenological ansatzes.

Even without a specific dynamical potential model, an essential requirement is that the constituent gluons be transversely polarized (with helicities $h_{1,2}=\pm 1$) in order to eliminate unphysical longitudinal states.
In the two-gluon helicity basis $|JM;h_1,h_2\rangle$, the parity operator $P$ and particle-exchange operator $P_{12}$ act as
\begin{equation}
\begin{aligned}
  P\,|JM;h_1,h_2\rangle &= (-1)^J |JM;-h_1,-h_2\rangle, \\
  P_{12}\,|JM;h_1,h_2\rangle &= (-1)^J |JM;h_2,h_1\rangle.
\end{aligned}
\end{equation}
Imposing definite parity and Bose exchange symmetry ($P_{12}=+1$) immediately forbids $J=1$ (the Landau--Yang theorem) and uniquely determines the angular-polarization states of the $0^{++}$ and $0^{-+}$ glueballs:
\begin{equation}
\begin{aligned}
  |0^{++}\rangle &= \frac{1}{\sqrt{2}}\bigl(|00;++\rangle + |00;--\rangle\bigr), \\
  |0^{-+}\rangle &= \frac{1}{\sqrt{2}}\bigl(|00;++\rangle - |00;--\rangle\bigr).
\end{aligned}
\label{eq:glueball-helicity-unique}
\end{equation}
For the $2^{++}$ glueball, two independent transverse helicity combinations are allowed,
\begin{equation}
\begin{aligned}
  |2^{++}M\rangle &= \frac{c_0}{\sqrt{2}}\bigl(|2M;++\rangle + |2M;--\rangle\bigr) \\
  &\quad + \frac{c_2}{\sqrt{2}}\bigl(|2M;+-\rangle + |2M;-+\rangle\bigr),
\end{aligned}
\label{eq:glueball-helicity-2pp}
\end{equation}
with $|c_0|^2+|c_2|^2=1$.

Additional dynamical input is needed to fix the mixing coefficients $c_0$ and $c_2$ of the $2^{++}$ state.
We adopt a simple ansatz motivated by the bag model~\cite{Barnes:1981kq}, in which free transverse gluons confined to a spherical cavity with the boundary condition $n_\mu G^{a\mu\nu}=0$ separate into transverse electric (TE) and transverse magnetic (TM) modes with $J^{PC}$ sequences $\mathrm{TE}(1^{+-},2^{--},\dots)$ and $\mathrm{TM}(1^{--},2^{+-},\dots)$.
Because the $1^{+-}$ TE mode lies lowest (with the $1^{--}$ TM mode roughly $0.35$--$0.4$ GeV higher at typical hadronic cavity radii), the lightest $0^{++},2^{++}$ doublet is naturally assigned to the $(\mathrm{TE})^2$ configuration, consistent with the lattice QCD spectrum~\cite{Chen:2005mg}.
Expressing the $j=1$ TE single-gluon mode in the helicity basis, $|1m;\mathrm{TE}\rangle = (|1m;-1\rangle - |1m;+1\rangle)/\sqrt{2}$, and coupling two $1^{+-}$ TE gluons to $J=2$ uniquely fixes the $2^{++}$ helicity coefficients to
\begin{equation}
  c_0 = \sqrt{\frac{1}{7}}, \qquad c_2 = -\sqrt{\frac{6}{7}}.
  \label{eq:tete-c0c2}
\end{equation}

To express these transverse states in the fixed-axis spin basis used in Eq.~\eqref{eq:decay_amp}, we expand each helicity state into the relative orbital--total spin ($LS$) basis $|JM;LS\rangle$ via the Jacob--Wick relation,
\begin{equation}
\begin{aligned}
  |JM;h_1,h_2\rangle
  &= \sum_{L,S}\sqrt{\frac{2L+1}{2J+1}}\,
  \langle L0;S,h_1-h_2|J,h_1-h_2\rangle \\
  &\quad\times \langle 1 h_1;1,-h_2|S,h_1-h_2\rangle\,|JM;LS\rangle.
\end{aligned}
\end{equation}
Substituting Eqs.~\eqref{eq:glueball-helicity-unique}--\eqref{eq:tete-c0c2} and writing the $LS$ basis states in spectroscopic notation $|{}^{2S+1}L_J\rangle$ (with $M$ suppressed) gives
\begin{equation}
\begin{aligned}
  |0^{++}\rangle &= \sqrt{\frac{2}{3}}\,|{}^1S_0\rangle + \sqrt{\frac{1}{3}}\,|{}^5D_0\rangle, \\
  |0^{-+}\rangle &= -|{}^3P_0\rangle, \\
  |2^{++}\rangle &= -\sqrt{\frac{5}{21}}\,|{}^5S_2\rangle + \sqrt{\frac{2}{21}}\,|{}^1D_2\rangle - \sqrt{\frac{2}{3}}\,|{}^5D_2\rangle.
\end{aligned}
\label{eq:glueball-ls-states}
\end{equation}
Notice that for $2^{++}$, the $|{}^5G_2\rangle$ component cancels identically for the $(\mathrm{TE})^2$ coefficients in Eq.~\eqref{eq:tete-c0c2}, as expected from coupling two $l=1$ TE modes ($L\le 2$).
The resulting glueball spin-spatial wave function is the direct product of radial wave function $\phi(k)$ and spin-angular part above, and it takes the form
\begin{equation}
\begin{aligned}
  \mathcal{G}^{JM}_{\lambda_1,\lambda_2}(\boldsymbol{k})
  &= \phi(k) \sum_{L,S} a_{LS}\, Y_{L,m_L}(\hat{\boldsymbol{k}}) \\
  &\quad\times \langle L m_L;S m_S|JM\rangle \langle 1\lambda_1;1\lambda_2|S m_S\rangle,
\end{aligned}
\label{eq:glueball-wf-ls}
\end{equation}
where $a_{LS}$ are the $LS$-coupling coefficients in Eq.~\eqref{eq:glueball-ls-states} and repeated magnetic quantum numbers $m_L,m_S$ are summed implicitly.
Notice that all $(L,S)$ components share the same radial wave function so as to ensure the transversality of the gluons.
Thus, $0^{++}$ and $0^{-+}$ each admit only a single radial function $\phi(k)$, whereas a general transverse $2^{++}$ state may carry two independent radial functions for each helicity combination in Eq.~\eqref{eq:glueball-helicity-2pp}, which reduce to a common $\phi(k)$ under the $(\mathrm{TE})^2$ ansatz.

In the absence of a specific two-gluon potential Hamiltonian, we model the radial profile $\phi(k)$ using simple harmonic oscillator (SHO) wave functions, which provide a reliable phenomenological approximation for low-lying hadrons once an appropriate scale parameter is chosen.
Motivated by the dominant orbital partial waves in Eq.~\eqref{eq:glueball-ls-states}, $S$-wave dominance ($2/3$) for $0^{++}$, pure $P$-wave for $0^{-+}$, and $D$-wave dominance ($16/21$) for $2^{++}$, we adopt the $1S$, $1P$, and $1D$ SHO radial wave functions for the $0^{++}$, $0^{-+}$, and $2^{++}$ glueballs, respectively:
\begin{equation}
\begin{aligned}
  \phi_{1S}(k) &= \mathcal{N}_G \frac{2}{\pi^{1/4}\beta_G^{3/2}}
  \exp\!\left(-\frac{k^2}{2\beta_G^2}\right), \\
  \phi_{1P}(k) &= \mathcal{N}_G \frac{2\sqrt{2}}{\sqrt{3}\,\pi^{1/4}\beta_G^{3/2}}
  \left(\frac{k}{\beta_G}\right)
  \exp\!\left(-\frac{k^2}{2\beta_G^2}\right), \\
  \phi_{1D}(k) &= \mathcal{N}_G \frac{4}{\sqrt{15}\,\pi^{1/4}\beta_G^{3/2}}
  \left(\frac{k}{\beta_G}\right)^2
  \exp\!\left(-\frac{k^2}{2\beta_G^2}\right),
\end{aligned}
\end{equation}
where $\beta_G$ is the oscillator scale parameter and the radial factors satisfy $\int_0^\infty dk\,k^2|\phi_{1S,1P,1D}(k)/\mathcal{N}_G|^2=1$.
The overall normalization constant $\mathcal{N}_G$ is fixed by the glueball state normalization condition,
\begin{equation}
  \frac{1}{2}\sum_{\lambda_1,\lambda_2}\int d^3k\,
  \left|\mathcal{G}^{JM}_{\lambda_1,\lambda_2}(\boldsymbol{k})
  + \mathcal{G}^{JM}_{\lambda_2,\lambda_1}(-\boldsymbol{k})\right|^2 = 1.
\end{equation}
Because every Bose-allowed partial wave in Eq.~\eqref{eq:glueball-ls-states} has even $L+S$, one has $\mathcal{G}^{JM}_{\lambda_2,\lambda_1}(-\boldsymbol{k})=\mathcal{G}^{JM}_{\lambda_1,\lambda_2}(\boldsymbol{k})$, which immediately yields $\mathcal{N}_G = 1/\sqrt{2}$.
The sensitivity of our results to the scale parameter $\beta_G$ will be examined in Sec.~\ref{sec:results}.

\section{Results and Discussion}\label{sec:results}
\subsection{Parameters}
In the numerical calculation, we adopt the dispersion relation
\begin{equation}
  \omega_g = \sqrt{m_g^2 + k^2},
\end{equation}
with constituent gluon mass $m_g=1.0$ GeV.
The glueball masses are taken as $m_{0^{++}}=1.7$ GeV, $m_{2^{++}}=2.4$ GeV, and $m_{0^{-+}}=2.5$ GeV from Lattice QCD calculation~\cite{Chen:2005mg}, and the constituent quark masses as $m_u=m_d=0.22$ GeV and $m_s=0.419$ GeV.
The final-state mesons are also described by SHO wave functions with effective scale parameters $\beta$ taken from Ref.~\cite{Chen:2023ukh} and listed in Table~\ref{tab:shobeta}.

\begin{table}[htbp]
 \centering
 \caption{Effective SHO parameters $\beta$ (GeV) for the meson wave functions.}
 \label{tab:shobeta}
 \begin{ruledtabular}
 \begin{tabular}{lcccccccc}
  Flavor & $1\,{}^1S_0$ & $1\,{}^3S_1$ & $2\,{}^1S_0$ & $2\,{}^3S_1$ & $1\,{}^1P_1$ & $1\,{}^3P_J$ & $2\,{}^1P_1$ & $2\,{}^3P_J$ \\
  \hline
  $q\bar q$ & 0.669 & 0.396 & 0.435 & 0.356 & 0.446 & 0.339 & 0.364 & 0.322 \\
  $q\bar s$ & 0.609 & 0.432 & 0.421 & 0.371 & 0.421 & 0.353 & 0.360 & 0.333 \\
  $s\bar s$ & 0.579 & 0.466 & 0.417 & 0.384 & 0.412 & 0.367 & 0.360 & 0.342 \\
 \end{tabular}
 \end{ruledtabular}
\end{table}

The meson set included in the calculation comprises: (i) the ground and first radially excited $0^{-+}$ nonets, (ii) the ground and first radially excited $1^{--}$ nonets, (iii) the ground-state $1^{++}$, $2^{++}$, and $1^{+-}$ nonets, and (iv) the ground and first radially excited scalar mesons $a_0$ and $K_0^*$, where we assign $a_0(980)$ and $K_0^*(1430)$ to the $1\,{}^3P_0$ ground states, and $a_0(1450)$ and $K_0^*(1950)$ to the $2\,{}^3P_0$ first radially excited states.
Higher-lying multiplets, such as the $1D$ nonets and the less well-established non-scalar $2P$ nonets, are not included in the present calculation.
Because the internal structure of the isoscalar scalar mesons remains uncertain, all channels containing $f_0(500)\equiv\sigma$, $f_0(980)$, $f_0(1370)$, or $f_0(1500)$ are omitted, while retaining the $a_0$ and $K_0^*$ channels.
The isospin-0 states are mixtures of the $\mathrm{SU}(3)$ singlet $|f_0\rangle=\sqrt{2/3}\,|n\bar n\rangle+\sqrt{1/3}\,|s\bar s\rangle$ and octet $|f_8\rangle=\sqrt{1/3}\,|n\bar n\rangle-\sqrt{2/3}\,|s\bar s\rangle$, with $n\bar n=(u\bar u+d\bar d)/\sqrt{2}$:
\begin{align}
  |f'\rangle &= \cos\theta_f |f_8\rangle - \sin\theta_f |f_0\rangle , \nonumber\\
  |f\rangle &= \sin\theta_f |f_8\rangle + \cos\theta_f |f_0\rangle .
\end{align}
Here $(f,f')$ denotes $(\eta',\eta)$, $(\omega,\phi)$, $(h_1(1170),h_1(1415))$, $(f_1(1285),f_1(1420))$, and $(f_2(1270),f_2'(1525))$, with mixing angles $\theta_P=-24.5^\circ$, $\theta_V=\arctan(1/\sqrt{2})\approx 35.3^\circ$ (ideal mixing for the vector nonet), $\theta_h=28^\circ$, $\theta_A=23^\circ$, and $\theta_T=27^\circ$, respectively, as suggested by the PDG~\cite{ParticleDataGroup:2024cfk}.
The $K_1$ states are mixtures of the $1^1P_1$ and $1^3P_1$ states, defined by
\begin{align}
  |K_1(1270)\rangle &= \cos\theta_K |1^1P_1\rangle + \sin\theta_K |1^3P_1\rangle, \nonumber\\
  |K_1(1400)\rangle &= -\sin\theta_K |1^1P_1\rangle + \cos\theta_K |1^3P_1\rangle,
\end{align}
with mixing angle $\theta_K=35^\circ$~\cite{Cheng:2011pb}.
In addition, we assign $\eta(1295)$ and $\omega(1420)$ to pure $n\bar n$, and $\eta(1475)$ and $\phi(1680)$ to pure $s\bar s$.

Because the decay width is proportional to $\alpha_s^2$, its absolute magnitude carries a substantial uncertainty associated with the choice of $\alpha_s$; for example, taking $\alpha_s=0.5$ yields a decay width roughly $2.8$ times larger than that for $\alpha_s=0.3$.
In the following, we therefore present the total widths in terms of $\alpha_s^2$ rather than fixing a specific value of $\alpha_s$.
Since $\alpha_s^2$ enters solely as an overall prefactor, it does not affect the relative branching fractions among different decay channels.

\subsection{Decays of the $0^{++}$ and $2^{++}$ glueballs}

The branching fractions and total retained widths of the $0^{++}$ glueball with a $1S$ SHO radial wave function, evaluated with the full quark-gluon vertex, are shown in Table~\ref{tab:results-scalar}.
We vary $\beta_G$ over three values ($0.3$, $0.4$, and $0.5$ GeV) to examine how the spatial extent of the glueball affects the results.
Only a limited number of two-body channels are open for the $0^{++}$ glueball.
While the total decay width depends strongly on $\beta_G$, the relative branching fractions vary only modestly, indicating that the spatial extent mainly sets the overall decay rate and has only a minor impact on the relative decay pattern.
The dominant modes are $K\bar{K}$ and $\pi\pi$, which together account for approximately $70\%$--$78\%$ of the two-body mesonic decay width, followed by $\eta\eta$ and $\rho\rho$.
The single channel newly opened beyond the nonrelativistic selection rules, $\pi\,a_1(1260)$, contributes only $0.1\%$--$0.2\%$.
\begin{table}[htbp]
 \centering
 \setlength{\tabcolsep}{8pt}
 \caption{Branching fractions $\mathcal B_i$ (\%) and total retained widths $\Gamma_{\mathrm{tot}}$ (MeV) of the $0^{++}$ glueball ($1S$ SHO radial) at $m_G=1.7$ GeV and $m_g=1.0$ GeV for $\beta_G=0.3$, $0.4$, and $0.5$ GeV.}
 \label{tab:results-scalar}
 \begin{ruledtabular}
 \begin{tabular}{lccc}
  Channel & \multicolumn{3}{c}{$\mathcal B_i$ (\%)} \\
  \cline{2-4}
   & $\beta_G=0.3$ & $\beta_G=0.4$ & $\beta_G=0.5$ \\
  \hline
  $K\,\bar K$ & $45.2$ & $48.2$ & $50.1$ \\
  $\pi\,\pi$ & $24.3$ & $26.3$ & $27.8$ \\
  $\eta\,\eta$ & $9.8$ & $10.6$ & $11.1$ \\
  $\rho\,\rho$ & $14.1$ & $10.5$ & $7.9$ \\
  $\omega\,\omega$ & $4.5$ & $3.3$ & $2.5$ \\
  $\eta\,\eta'$ & $0.5$ & $0.5$ & $0.5$ \\
  $\pi\,\pi(1300)$ & $1.4$ & $0.4$ & $0.1$ \\
  $\pi\,a_1(1260)$ & $0.2$ & $0.1$ & $0.1$ \\
  \hline
  $\Gamma_{\mathrm{tot}}$ (MeV) & $172.1\,\alpha_s^2$ & $266.5\,\alpha_s^2$ & $335.7\,\alpha_s^2$ \\
 \end{tabular}
 \end{ruledtabular}
\end{table}

The branching fractions and total retained widths of the $2^{++}$ glueball with a $1D$ SHO radial wave function at $\beta_G=0.3$, $0.4$, and $0.5$ GeV are shown in Table~\ref{tab:results-tensor}.
As in the $0^{++}$ case, the branching fractions of the ground-state channels vary only mildly with $\beta_G$, whereas channels containing radially excited $2S$ mesons ($\rho\,\rho(1450)$ and $K^*(1410)\,\bar K^*+\mathrm{c.c.}$) exhibit a more pronounced $\beta_G$ dependence due to their radial nodes.
Overall, the vector-vector modes and $a_0(980)\,a_2(1320)$ dominate, together accounting for approximately $80\%$ of the retained width.
All channels forbidden in the nonrelativistic limit contribute only $5.2\%$--$8.1\%$ of the total width, with $\pi\,a_1(1260)$ ($2.6\%$--$4.3\%$) being the largest individual relativistic-only mode.
All $0^-+0^-$ channels (such as $K\bar{K}$ and $\pi\pi$ at $0.2\%$--$0.3\%$) are suppressed by orbital-transfer suppression.

\begin{table}[htbp]
 \centering
 \renewcommand{\arraystretch}{0.92}
 \setlength{\tabcolsep}{4pt}
 \caption{Branching fractions $\mathcal B_i$ (\%) and total retained widths $\Gamma_{\mathrm{tot}}$ (MeV) of the $2^{++}$ glueball ($1D$ SHO radial) at $m_G=2.4$ GeV and $m_g=1.0$ GeV for $\beta_G=0.3$, $0.4$, and $0.5$ GeV. The remaining $17$ open channels with $\mathcal B_i<0.1\%$ at $\beta_G=0.4$ GeV are summed in the last row.}
 \label{tab:results-tensor}
 \begin{ruledtabular}
 \begin{tabular}{lccc}
  Channel & \multicolumn{3}{c}{$\mathcal B_i$ (\%)} \\
  \cline{2-4}
   & $\beta_G=0.3$ & $\beta_G=0.4$ & $\beta_G=0.5$ \\
  \hline
  $K^*\,\bar K^*$ & $29.8$ & $28.1$ & $25.9$ \\
  $\rho\,\rho$ & $22.4$ & $18.9$ & $15.8$ \\
  $\phi\,\phi$ & $12.6$ & $13.4$ & $13.8$ \\
  $a_0(980)\,a_2(1320)$ & $9.3$ & $7.8$ & $6.4$ \\
  $\omega\,\omega$ & $7.5$ & $6.3$ & $5.3$ \\
  $\rho\,\rho(1450)$ & $3.3$ & $5.9$ & $7.4$ \\
  $\pi\,a_1(1260)$ & $2.6$ & $3.5$ & $4.3$ \\
  $K\,\bar K_1(1400)+\mathrm{c.c.}$ & $1.8$ & $2.3$ & $2.8$ \\
  $K^*(1410)\,\bar K^*+\mathrm{c.c.}$ & $\sim 10^{-2}$ & $2.1$ & $5.4$ \\
  $\omega(1420)\,\omega$ & $1.0$ & $1.9$ & $2.5$ \\
  $K^*\,\bar K_2^*(1430)+\mathrm{c.c.}$ & $2.1$ & $1.6$ & $1.2$ \\
  $K^*\,\bar K_1(1400)+\mathrm{c.c.}$ & $1.8$ & $1.4$ & $1.2$ \\
  $K^*\,\bar K_0^*(1430)+\mathrm{c.c.}$ & $0.9$ & $0.9$ & $0.9$ \\
  $\rho\,b_1(1235)$ & $0.7$ & $0.8$ & $1.0$ \\
  $K\,\bar K_1(1270)+\mathrm{c.c.}$ & $0.6$ & $0.8$ & $0.9$ \\
  $h_1(1170)\,h_1(1170)$ & $0.5$ & $0.7$ & $0.9$ \\
  $\eta\,f_1(1285)$ & $0.5$ & $0.6$ & $0.7$ \\
  $\pi\,a_2(1320)$ & $0.4$ & $0.5$ & $0.6$ \\
  $a_0(980)\,a_0(980)$ & $0.3$ & $0.4$ & $0.5$ \\
  $\omega\,h_1(1170)$ & $0.3$ & $0.3$ & $0.4$ \\
  $\eta\,f_1(1420)$ & $0.2$ & $0.3$ & $0.4$ \\
  $K\,\bar K_2^*(1430)+\mathrm{c.c.}$ & $0.3$ & $0.3$ & $0.3$ \\
  $K\,\bar K$ & $0.2$ & $0.3$ & $0.3$ \\
  $\pi\,\pi$ & $0.2$ & $0.2$ & $0.2$ \\
  $\eta'\,f_1(1285)$ & $0.1$ & $0.2$ & $0.2$ \\
  $K^*\,\bar K_1(1270)+\mathrm{c.c.}$ & $0.4$ & $0.1$ & $0.1$ \\
  $\eta\,f_2(1270)$ & $0.1$ & $0.1$ & $0.1$ \\
  Others ($17$ channels) & $0.2$ & $0.3$ & $0.4$ \\
  \hline
  $\Gamma_{\mathrm{tot}}$ (MeV) & $426.6\,\alpha_s^2$ & $447.4\,\alpha_s^2$ & $373.1\,\alpha_s^2$ \\
 \end{tabular}
 \end{ruledtabular}
\end{table}

Our results for both the $0^{++}$ and $2^{++}$ glueballs are qualitatively consistent with earlier studies based on a chiral hadronic model~\cite{Vereijken:2023jor} and the Fierz rearrangement method~\cite{Tan:2026crv}, which likewise find that $K\bar{K}$ and $\pi\pi$ dominate $0^{++}$ glueball decays whereas $K^*\bar{K}^*$ and $\rho\rho$ dominate $2^{++}$ glueball decays.

\subsection{Decays of the $0^{-+}$ glueball}

The branching fractions and total retained widths of the $0^{-+}$ glueball with a $1P$ SHO radial wave function at $\beta_G=0.3$, $0.4$, and $0.5$ GeV are presented in Table~\ref{tab:results-pseudoscalar}.
All two-$S$-wave channels are either forbidden or strongly suppressed. In the nonrelativistic limit, all two-$S$-wave channels except the $K\bar{K}^*$-type ($0^-+1^-$) modes are forbidden by parity, $C$-parity, or the nonrelativistic selection rules.
Although the relativistic spin-singlet vertex component lifts the nonrelativistic selection rules and opens $12$ additional $C$-parity-allowed channels, all of these newly opened modes remain small, accounting together for only approximately $5\%$ of the retained width.
Meanwhile, the $K\bar{K}^*+\mathrm{c.c.}$ channel remains strongly suppressed by both orbital-transfer suppression and generalized $G$-parity~\cite{Lipkin:1981ak,Lipkin:1981uc}, which holds in the $\mathrm{SU}(3)_F$ limit $m_q=m_s$ through the destructive cancellation between the light- and strange-quark terms of the symmetrized energy $\delta$ function in Eq.~\eqref{eq:decay_amp} in our model.

This leaves $S+P$-wave meson pairs overwhelmingly dominant.
The five vector--axial-vector modes $K^*\,\bar K_1(1270)+\mathrm{c.c.}$, $\rho\,b_1(1235)$, $\phi\,h_1(1415)$, $\omega\,h_1(1170)$, and $K^*\,\bar K_1(1400)+\mathrm{c.c.}$ together account for approximately $75\%$--$77\%$ of the retained width across $\beta_G=0.3$--$0.5$ GeV.
Among the scalar-pseudoscalar channels, the radially excited mode $\pi(1300)\,a_0(980)$ contributes $6.7\%$--$12.3\%$, whereas the ground-state channels $K\,\bar K_0^*(1430)+\mathrm{c.c.}$ and $\pi\,a_0(980)$ have smaller contributions.

\begin{table}[htbp]
 \centering
 \renewcommand{\arraystretch}{0.90}
 \setlength{\tabcolsep}{4pt}
 \caption{Branching fractions $\mathcal B_i$ (\%) and total retained widths $\Gamma_{\mathrm{tot}}$ (MeV) of the $0^{-+}$ glueball ($1P$ SHO radial) at $m_G=2.5$ GeV and $m_g=1.0$ GeV for $\beta_G=0.3$, $0.4$, and $0.5$ GeV.}
 \label{tab:results-pseudoscalar}
 \begin{ruledtabular}
 \begin{tabular}{lccc}
  Channel & \multicolumn{3}{c}{$\mathcal B_i$ (\%)} \\
  \cline{2-4}
   & $\beta_G=0.3$ & $\beta_G=0.4$ & $\beta_G=0.5$ \\
  \hline
  $K^*\,\bar K_1(1270)+\mathrm{c.c.}$ & $27.3$ & $28.1$ & $28.5$ \\
  $\rho\,b_1(1235)$ & $24.5$ & $24.3$ & $23.9$ \\
  $\phi\,h_1(1415)$ & $9.1$ & $9.9$ & $10.6$ \\
  $\pi(1300)\,a_0(980)$ & $12.3$ & $9.0$ & $6.7$ \\
  $\omega\,h_1(1170)$ & $8.0$ & $8.0$ & $7.9$ \\
  $K^*\,\bar K_1(1400)+\mathrm{c.c.}$ & $6.0$ & $6.3$ & $6.5$ \\
  $K\,\bar K_0^*(1430)+\mathrm{c.c.}$ & $2.4$ & $2.6$ & $2.8$ \\
  $K\,\bar K_0^*(1950)+\mathrm{c.c.}$ & $1.4$ & $1.8$ & $2.2$ \\
  $\rho\,\rho$ & $1.5$ & $1.4$ & $1.4$ \\
  $K^*\,\bar K^*$ & $1.2$ & $1.3$ & $1.4$ \\
  $\pi\,a_0(980)$ & $1.0$ & $1.2$ & $1.3$ \\
  $K^*(1410)\,\bar K+\mathrm{c.c.}$ & $1.1$ & $1.1$ & $0.9$ \\
  $\pi\,a_0(1450)$ & $0.5$ & $0.7$ & $1.0$ \\
  $\pi\,a_2(1320)$ & $0.6$ & $0.7$ & $0.7$ \\
  $a_0(980)\,a_1(1260)$ & $0.5$ & $0.5$ & $0.5$ \\
  $K(1460)\,\bar K^*+\mathrm{c.c.}$ & $0.4$ & $0.5$ & $0.7$ \\
  $\omega\,\omega$ & $0.5$ & $0.5$ & $0.5$ \\
  $K^*\,\bar K_2^*(1430)+\mathrm{c.c.}$ & $0.4$ & $0.4$ & $0.3$ \\
  $\rho\,\rho(1450)$ & $0.1$ & $0.3$ & $0.6$ \\
  $a_1(1260)\,a_1(1260)$ & $0.4$ & $0.3$ & $0.2$ \\
  $\phi\,\phi$ & $0.2$ & $0.3$ & $0.3$ \\
  $\phi\,h_1(1170)$ & $0.2$ & $0.2$ & $0.2$ \\
  $\eta\,f_2(1270)$ & $0.2$ & $0.2$ & $0.2$ \\
  $\omega\,h_1(1415)$ & $0.1$ & $0.1$ & $0.1$ \\
  $\omega(1420)\,\omega$ & $\sim 10^{-2}$ & $0.1$ & $0.2$ \\
  $K\,\bar K^*+\mathrm{c.c.}$ & $\sim 10^{-2}$ & $0.1$ & $0.1$ \\
  $h_1(1170)\,h_1(1170)$ & $\sim 10^{-2}$ & $0.1$ & $0.1$ \\
  $K^*(1410)\,\bar K^*+\mathrm{c.c.}$ & $\sim 10^{-3}$ & $0.1$ & $0.2$ \\
  $b_1(1235)\,b_1(1235)$ & $\sim 10^{-2}$ & $\sim 10^{-2}$ & $0.1$ \\
  $\eta'\,f_2(1270)$ & $\sim 10^{-2}$ & $\sim 10^{-2}$ & $\sim 10^{-2}$ \\
  $K\,\bar K_2^*(1430)+\mathrm{c.c.}$ & $\sim 10^{-2}$ & $\sim 10^{-3}$ & $\sim 10^{-3}$ \\
  $\eta\,f_2'(1525)$ & $\sim 10^{-3}$ & $\sim 10^{-3}$ & $\sim 10^{-3}$ \\
  $\eta'\,f_2'(1525)$ & $\sim 10^{-5}$ & $\sim 10^{-5}$ & $\sim 10^{-5}$ \\
  \hline
  $\Gamma_{\mathrm{tot}}$ (MeV) & $574.9\,\alpha_s^2$ & $935.6\,\alpha_s^2$ & $1068.5\,\alpha_s^2$ \\
 \end{tabular}
 \end{ruledtabular}
\end{table}

If the pseudoscalar glueball has only small mixing with conventional pseudoscalar mesons, experimental searches should therefore focus on these $S+P$-wave meson-pair modes.
Based on its two-body decays, several classes of multi-meson final states are particularly promising for searching for the $0^{-+}$ glueball:
(i) the $K\bar{K}3\pi$ final state, which provides access to the leading $K^*\bar{K}_1(1270/1400)+\mathrm{c.c.}$ channels (as well as $\pi(1300)a_0(980)\to K\bar{K}3\pi$);
(ii) the $6\pi$ final state, where prominent contributions from the intermediate $\rho b_1(1235)$ and $\omega h_1(1170)$ channels are expected;
(iii) the $\phi K\bar{K}\pi$ (or $2K2\bar{K}\pi$) final state, populated through the $\phi h_1(1415)$ channel;
(iv) three-pseudoscalar final states such as $K\bar{K}\pi$ and $\eta\pi\pi$, populated via $K\bar{K}_0^*(1430/1950)+\mathrm{c.c.}\to K\bar{K}\pi$ and $\pi a_0(980)\to \eta\pi\pi,\,K\bar{K}\pi$.

In addition to direct two-meson decays, gluon self-interactions can also mediate transitions between glueballs, proceeding at leading order via $(gg)\to (gg)+(gg)$.
Although direct decays of the lowest-lying glueballs into two lighter glueballs are kinematically forbidden by phase space, one outgoing gluon pair can hadronize into light mesons while the other forms a lighter glueball.
For the $0^{-+}$ glueball, such transitions into the lighter $0^{++}$ glueball, $G(0^{-+})\to G(0^{++})+\eta^{(\prime)}/\pi\pi$, may contribute through channels such as $f_0(1500)/f_0(1710)+\mathrm{mesons}$ if assuming $f_0(1500)$ and $f_0(1710)$ carry substantial $0^{++}$ glueball components, and can likewise manifest in three-pseudoscalar final states such as $K\bar{K}\eta^{(\prime)}$ and $\eta^{(\prime)}\pi\pi$.

Finally, we compare our results with previous theoretical studies of $0^{-+}$ glueball decays.
In Ref.~\cite{Tan:2026crv}, the authors evaluated the relative two-body decay widths using the Fierz rearrangement method and found $\omega\phi$ and $\omega\omega$ to be the largest channels.
In our model, however, $\omega\phi$ vanishes under ideal flavor mixing, while $\omega\omega$ is forbidden by the nonrelativistic selection rules and remains strongly suppressed at only $\sim 0.5\%$ even with the full relativistic vertex.
Apparently, a naive Fierz rearrangement does not incorporate the $^3S_1$ spin structure of the leading $g\to q\bar{q}$ vertex that underlies this suppression.
Once those vector-vector modes are excluded, the Fierz rearrangement results become qualitatively consistent with ours, likewise identifying $\rho b_1(1235)$ and $K^*\bar{K}_1(1270)$ as dominant decay modes of the $0^{-+}$ glueball.
In Ref.~\cite{Eshraim:2012jv}, an effective chiral Lagrangian approach was used to study $0^{-+}$ glueball decays into pseudoscalar and scalar mesons, including only the $PPP$ and $PS$ couplings; these cover only a subset of the open decay modes, and in our microscopic calculation the three-pseudoscalar final states arise naturally as sequential decays of $S+P$-wave two-body channels. 

At present, only three pseudoscalar decay channels have been observed for the $0^{-+}$ glueball candidate $X(2370)$~\cite{BESIII:2010gmv,BESIII:2019wkp,BESIII:2026rzt}.
It is interesting to search for other decay channels of the $X(2370)$, and compare them with our predictions.

\section{Summary}\label{sec:summary}

In this work, we have studied the two-meson strong decays of the lowest-lying pure two-gluon glueballs ($J^{PC}=0^{++}$, $2^{++}$, and $0^{-+}$) within a constituent-gluon model based on the perturbative QCD quark-gluon vertex and transverse two-gluon wave functions.
In the nonrelativistic $^3S_1$ vertex limit, the spin structure and gluon Bose exchange symmetry yield two exact selection rules (forbidding amplitudes with $P_G(-1)^{S_B+S_C}=-1$ and decays of negative-parity glueballs into two $S$-wave mesons with identical spatial wave functions), together with a broader orbital-transfer suppression favoring internal meson orbital excitations ($L_B,L_C$) over the inter-meson relative orbit ($L_{BC}$).
When the full relativistic Dirac vertex is retained, these nonrelativistic selection rules are only softly broken.
Adopting $1S$, $1D$, and $1P$ SHO radial profiles for the $0^{++}$, $2^{++}$, and $0^{-+}$ states, respectively, we evaluated the decay widths and relative branching fractions across three representative values of the harmonic oscillator scale parameter $\beta_G$.

Although the total widths scale with $\alpha_s^2$ and depend sensitively on $\beta_G$, the relative branching fractions of the leading channels remain qualitatively stable.
For the $0^{++}$ glueball ($m_{0^{++}}=1.7$~GeV), $K\bar{K}$ and $\pi\pi$ are the dominant modes, followed by $\eta\eta$ and $\rho\rho$.
For the $2^{++}$ glueball ($m_{2^{++}}=2.4$~GeV), vector-vector channels ($K^*\bar{K}^*$, $\rho\rho$, $\phi\phi$, and $\omega\omega$) together with $a_0(980)a_2(1320)$ account for the bulk of the decay width, whereas $0^-+0^-$ modes are strongly suppressed.
For the $0^{-+}$ glueball ($m_{0^{-+}}=2.5$~GeV), all two-$S$-wave channels are either forbidden in the nonrelativistic limit or heavily suppressed (including $K\bar{K}^*+\mathrm{c.c.}$), leaving $S+P$-wave meson pairs overwhelmingly dominant; the leading two-body modes are the vector--axial-vector channels $K^*\bar{K}_1(1270/1400)+\mathrm{c.c.}$, $\rho\,b_1(1235)$, $\phi\,h_1(1415)$, and $\omega\,h_1(1170)$, along with the radially excited scalar-pseudoscalar mode $\pi(1300)\,a_0(980)$, whereas ground-state scalar-pseudoscalar modes such as $K\bar{K}_0^*(1430)+\mathrm{c.c.}$ and $\pi\,a_0(980)$ give smaller contributions.

These results suggest focusing experimental searches for the $0^{-+}$ glueball on four classes of multi-meson final states: $K\bar{K}3\pi$, $6\pi$, and $\phi K\bar{K}\pi$ (or $2K2\bar{K}\pi$) populated by the leading $S+P$-wave modes, together with three-pseudoscalar final states such as $K\bar{K}\pi$ and $\eta\pi\pi$.
In addition, glueball-to-glueball transitions $G(0^{-+})\to G(0^{++})+\eta^{(\prime)}/\pi\pi$ may also contribute, e.g., to $K\bar{K}\eta^{(\prime)}$ and $\eta^{(\prime)}\pi\pi$ via $f_0(1500)/f_0(1710)\eta^{(\prime)}$.
Searching for these multi-meson modes in ongoing and future experiments, in particular for the $0^{-+}$ glueball candidate $X(2370)$ where only three-pseudoscalar decays have been observed so far, will provide a concrete test of our predictions and help identify glueball states.

\begin{acknowledgments}
This work is supported by the National Natural Science Foundation of China under Grant No.~12305087.
\end{acknowledgments}

\appendix
\setcounter{secnumdepth}{2}

\section{Field theory conventions and amplitude}\label{app:field-conventions}
We use $g_{\mu\nu}=\operatorname{diag}(1,-1,-1,-1)$,
$x=(t,\boldsymbol x)$, and $p\cdot x=E_{\boldsymbol p}t-\boldsymbol p\cdot\boldsymbol x$.
For the spinors, we use the normalization
\begin{align}
    \bar{u}^s(p)u^{s'}(p) &= -\bar{v}^s(p)v^{s'}(p) = (2m)\delta_{s,s'},\\
    u^{s\dagger}(p)u^{s'}(p) &= v^{s\dagger}(p)v^{s'}(p) = (2E_{\boldsymbol{p}})\delta_{s,s'} \,.
\end{align}
In the Dirac representation, the explicit forms of the spinors are
\begin{align*}
    u^{s}(p) = \sqrt{E+m} \begin{pmatrix}
        \chi_s \\
        \frac{\boldsymbol{\sigma}\cdot\boldsymbol{p}\,\chi_s}{E+m}
    \end{pmatrix}, 
    v^{s}(p) = \sqrt{E+m} \begin{pmatrix}
        \frac{\boldsymbol{\sigma}\cdot\boldsymbol{p}\,\tilde{\chi}_s}{E+m}  \\ \tilde{\chi}_s
    \end{pmatrix}.
\end{align*}
Here $\chi_s^\dagger\chi_{s'}=\delta_{ss'}$ and
$\tilde\chi_s=-i\sigma_2\chi_s^*$.
The spinor fields, with color indices suppressed, are
\begin{align*}
    \psi(x) &= \int \frac{d^3p}{(2\pi)^{\frac{3}{2}}} \frac{1}{\sqrt{2E_{\boldsymbol{p}}}}
    \left( b_{\boldsymbol{p},s} u^{s}(p) e^{-ip\cdot x}  + d^{\dagger}_{\boldsymbol{p},s} v^{s}(p)e^{ip\cdot x} \right), \\
    \bar\psi(x) &= \int \frac{d^3p}{(2\pi)^{\frac{3}{2}}} \frac{1}{\sqrt{2E_{\boldsymbol{p}}}}
    \left( d_{\boldsymbol{p},s}\bar v^{s}(p)e^{-ip\cdot x}  + b^{\dagger}_{\boldsymbol{p},s}\bar u^{s}(p)e^{ip\cdot x} \right).
\end{align*}
The creation and annihilation operators obey the anticommutation rules
\begin{equation}
    \{b_{\boldsymbol{p},s},b_{\boldsymbol{q},s'}^\dagger\} = \{ d_{\boldsymbol{p},s},d_{\boldsymbol{q},s'}^\dagger \} = \delta^{(3)}(\boldsymbol p-\boldsymbol q)\delta_{s,s'} \,,
\end{equation}
with all other anticommutators equal to zero. The equal-time field anticommutators are
\begin{align}
    \{ \psi_\alpha(t,\boldsymbol x),\psi_\beta^\dagger(t,\boldsymbol y) \} &= \delta^{(3)}(\boldsymbol x-\boldsymbol y)\delta_{\alpha\beta}\,,\nonumber\\
    \{ \psi_\alpha(t,\boldsymbol x),\psi_\beta(t,\boldsymbol y) \} &= \{ \psi_\alpha^\dagger(t,\boldsymbol x),\psi_\beta^\dagger(t,\boldsymbol y) \}=0\,.
\end{align}
The quark and antiquark one-particle states therefore have unit $\delta^{(3)}$ normalization; for example,
\begin{equation}
    \langle \boldsymbol{p},s| \boldsymbol{q},s'\rangle = \langle 0| \{b_{\boldsymbol{p},s},b^\dagger_{\boldsymbol{q},s'}\} |0\rangle = \delta^{(3)}(\boldsymbol{p}-\boldsymbol{q})\delta_{s,s'} \,.
\end{equation}
For the transverse gluon field, use the fixed-axis spherical basis
$e^\mu_\lambda=(0,\boldsymbol e_\lambda)$ defined in the vertex section:
\begin{equation}
 A_a^\mu(x)=\int
 \frac{d^3k}{(2\pi)^{\frac{3}{2}}\sqrt{2\omega_k}}
 \left[e^\mu_\lambda a_{\boldsymbol k,\lambda,a}e^{-ik\cdot x}
 +e^{\mu*}_\lambda a^\dagger_{\boldsymbol k,\lambda,a}e^{ik\cdot x}\right]
\end{equation}

In the above conventions, the $S$-matrix element for the decay of a glueball into two mesons is
\begin{widetext}
\begin{equation}
\begin{aligned}
  & \langle BC|S-1|G\rangle \nonumber\\
  &= \left[ \int d^3k_1 d^3k_2 \,\delta^{(3)}(\boldsymbol{k}_1+\boldsymbol{k}_2 - \boldsymbol{P}_G) ...\right]
  \left[ \int d^3p_1 d^3p_2 d^3p_3 d^3p_4 \,\delta^{(3)}(\boldsymbol{p}_1+\boldsymbol{p}_3-\boldsymbol{P}_B) \delta^{(3)}(\boldsymbol{p}_2+\boldsymbol{p}_4-\boldsymbol{P}_C) ...\right] \nonumber\\ 
  &\quad\times \bigg[ -\frac{g_s^2}{2!} \int \frac{d^3p_q d^3p_{\bar{q}}d^3 p_g d^3 p_q' d^3p_{\bar{q}}' d^3 p_g' }{(2\pi)^9}(2\pi)^8 \delta^{(4)}(p_q + p_{\bar{q}} - p_g) \delta^{(4)}(p_q' + p_{\bar{q}}' - p_g')
  \frac{V^{\lambda_g}_{s_qs_{\bar q}}V^{\lambda_g'}_{s_q's_{\bar q}'}}{\sqrt{2\omega_g}\sqrt{2\omega_g'}}\,...\bigg] \nonumber\\
  &\quad\times  \langle \boldsymbol{p}_1, \boldsymbol{p}_3; \boldsymbol{p}_4, \boldsymbol{p}_2 | b^\dagger_{\boldsymbol{p}_{q}}d^\dagger_{\boldsymbol{p}_{\bar{q}}}a_{\boldsymbol{p}_{g}} b^\dagger_{\boldsymbol{p}_q'} d^\dagger_{\boldsymbol{p}_{\bar{q}}'}a_{\boldsymbol{p}_{g}'} | \boldsymbol{k}_1, \boldsymbol{k}_2 \rangle \,. \nonumber\\
  &= \left[ \int d^3p_1 d^3p_2 d^3p_3 d^3p_4 \,\delta^{(3)}(\boldsymbol{p}_1+\boldsymbol{p}_3-\boldsymbol{P}_B) \delta^{(3)}(\boldsymbol{p}_2+\boldsymbol{p}_4-\boldsymbol{P}_C) ...\right] \nonumber\\
  &\quad\times \frac{g_s^2}{2\pi}\int d^3k_1 d^3k_2\,
  \delta^{(3)}(\boldsymbol{k}_1+\boldsymbol{k}_2-\boldsymbol P_G)
  \frac{1}{\sqrt{2\omega_1}\sqrt{2\omega_2}}
  \delta^{(4)}(p_1+p_2-k_1)\delta^{(4)}(p_3+p_4-k_2)\nonumber\\
  &\quad\times
  V^{\lambda_1}_{s_1s_2} V^{\lambda_2}_{s_4s_3}
  \Big[\mathcal G^{M_G}_{\lambda_1\lambda_2}(\boldsymbol k)
  +\mathcal G^{M_G}_{\lambda_2\lambda_1}(-\boldsymbol k)\Big]\,...\nonumber\\
  &= -i(2\pi)\delta^{(4)}\left(\sum p_i-\sum k_i\right) \frac{ig_s^2}{(2\pi)^2}
  \left[\int d^3k_1 d^3p_1 d^3p_2 \frac{\delta^{(4)}(p_1+p_2-k_1)}{2} ... + \int d^3k_2 d^3p_3 d^3p_4 \frac{\delta^{(4)}(p_3+p_4-k_2)}{2}...   \right]\nonumber\\
  &\simeq -i(2\pi)\delta^{(4)}(P_B + P_C - P_G)\,\mathcal{M} 
\end{aligned}\label{eq:constituent-energy-assumptions}
\end{equation}
\end{widetext}

The two equal connected quark contractions cancel the Dyson factor $1/2!$. 
In the second equality, the two gluon contractions (the direct diagram shown in Fig.~\ref{fig:two-vertex-amplitudes} with $g_1\to q_1\bar{q}_2$, $g_2\to q_4\bar{q}_3$, and the exchanged diagram obtained by interchanging $g_1\leftrightarrow g_2$) have been combined into a symmetric form.
Before replacing the internal total-energy delta by the external bound-state energy delta, we symmetrize using the identity
\begin{equation}
 \delta(A)\delta(B)=\delta(A+B)\frac{\delta(A)+\delta(B)}2.
\end{equation}
In deriving the last line, we have used the constituent energy approximation $E_B\simeq E_1+E_3$, $E_C\simeq E_2+E_4$, and $E_G\simeq \omega_1+\omega_2$ to factor out an external bound-state energy delta. In the glueball rest frame ($\boldsymbol{P}_G=\boldsymbol{0}$, $\boldsymbol{P}_B=-\boldsymbol{P}_C=\boldsymbol{P}$), the constituent quark momenta $\boldsymbol{p}_i$ are expressed in terms of $\boldsymbol{q}_B$, $\boldsymbol{q}_C$, and $\boldsymbol{P}$ as
\begin{equation}
\begin{aligned}
  \boldsymbol{p}_1 &= \boldsymbol{q}_B + \alpha\boldsymbol{P}, &
  \boldsymbol{p}_3 &= -\boldsymbol{q}_B + (1-\alpha)\boldsymbol{P}, \\
  \boldsymbol{p}_2 &= -\boldsymbol{q}_C - \alpha\boldsymbol{P}, &
  \boldsymbol{p}_4 &= \boldsymbol{q}_C - (1-\alpha)\boldsymbol{P},
\end{aligned}
\end{equation}
where $\alpha = m_1/(m_1+m_3) = m_2/(m_4+m_2)$. Changing the integration variables from $\boldsymbol{p}_i$ to $\boldsymbol{q}_{B,C}$ then yields the decay amplitude in Eq.~\eqref{eq:decay_amp}.

\section{Simplification of amplitude integral}\label{app:amplitude-integral}
Here, we simplify the integral involved in the amplitude. We consider the first-vertex contribution with $m_2=m_1$, $m_4=m_3$, and gluon dispersion $\omega_1(\boldsymbol k)=\omega_2(-\boldsymbol k)=\omega_g(k)$. The amplitude is of the form
\begin{align}
 &\mathcal M^{M_G M_B M_C}(\boldsymbol P) \nonumber\\
 &=\frac{i g_s^2}{(2\pi)^2}\frac{\sqrt2}{3}
 \int d^3q_B\,d^3q_C \frac{\delta(E_1+E_2-\omega_1)}
 {\sqrt{2\omega_1(\boldsymbol k)}\sqrt{2\omega_2(-\boldsymbol k)}} \nonumber\\
 &\quad\times\mathcal W^{M_G M_B M_C}(\boldsymbol q_B,\boldsymbol q_C,\boldsymbol k;\boldsymbol P)\nonumber\\
 &=\frac{i g_s^2}{(2\pi)^2}\frac{\sqrt2}{3}
 \int d^3Q\,d^3k\, \frac{\delta(E_1+E_2-\omega_g)}{2\omega_g(\boldsymbol k)} \nonumber\\
 &\quad\times \mathcal{W}^{M_G M_B M_C}(\boldsymbol{Q}+\boldsymbol{k}/2,\boldsymbol{Q}-\boldsymbol{k}/2,\boldsymbol k;\boldsymbol P),
\end{align}
where we have changed the integration variables to $\boldsymbol{Q}=(\boldsymbol{q}_B+\boldsymbol{q}_C)/2$ and $\boldsymbol{k}=\boldsymbol{q}_B-\boldsymbol{q}_C$. To integrate the $\delta$ function, we parametrize the momenta $\boldsymbol{p}_{1,2}$ in terms of their values in the rest frame of the gluon. In the rest frame of the gluon, the momenta of quarks 1 and 2 are
\begin{equation}
  p_1^*=\left(\frac{m_g}{2},p_* \boldsymbol{n}\right),\quad p_2^* = \left(\frac{m_g}{2},-p_*\boldsymbol{n}\right),
\end{equation}
where $p_*=\sqrt{m_g^2/4-m_1^2}$ and $|\boldsymbol n|=1$.
Their momenta in the frame where the gluon has momentum $\boldsymbol{k}$ can be obtained by a boost along the $\hat{\boldsymbol{k}}$ direction with $\gamma=\omega_g/m_g$ and $\beta=k/\omega_g$, explicitly, we have
\begin{align*}
  E_1 &= \gamma \left(\frac{m_g}{2} + \beta p_* u\right) = \frac{\omega_g}{2}+\frac{kp_*u}{m_g},\\
  \boldsymbol{p}_1 &= p_* \boldsymbol{n}_\perp + \gamma\left( \beta \frac{m_g}{2} + p_*u \right)\hat{\boldsymbol{k}} \\
  &= p_*\boldsymbol{n}_{\perp} + \gamma p_* u\hat{\boldsymbol{k}} + \frac{\boldsymbol{k}}{2}, \\
  E_2 &= \gamma \left(\frac{m_g}{2} - \beta p_* u\right) = \frac{\omega_g}{2}-\frac{kp_*u}{m_g}, \\
  \boldsymbol{p}_2 &= -p_* \boldsymbol{n}_\perp + \gamma\left( \beta \frac{m_g}{2} - p_*u \right)\hat{\boldsymbol{k}} \\
  &= -p_*\boldsymbol{n}_{\perp} - \gamma p_* u\hat{\boldsymbol{k}} + \frac{\boldsymbol{k}}{2},
\end{align*}
where $u=\boldsymbol{n}\cdot \hat{\boldsymbol{k}}$, $\boldsymbol{n}_\perp=\boldsymbol{n}-u\hat{\boldsymbol{k}}$. In terms of this parametrization, we have
\begin{equation}
  \boldsymbol{Q} = p_*\left( \boldsymbol{n}_\perp + \gamma u\hat{\boldsymbol{k}}\right) - \alpha \boldsymbol{P} ,
\end{equation}
where $\alpha=m_1/(m_1+m_3)=m_2/(m_4+m_2)$. In order to eliminate the $\delta$ function, at fixed $k$ and $\gamma$, we replace $p_*$ by $\rho\geq0$ and define
\begin{equation}
  \boldsymbol{Q}(\rho) = \rho\left( \boldsymbol{n}_\perp + \gamma u\hat{\boldsymbol{k}}\right) - \alpha \boldsymbol{P}.
\end{equation}
Note that this parametrization only rescales the momentum along $\hat{\boldsymbol{k}}$ by the factor $\gamma$, so we have
\begin{equation}
  d^3Q = \gamma \rho^2 d\rho\, d\Omega_n.
\end{equation}
The energies of the two quarks are
\begin{equation}
  E_{1,2}(\rho)=\sqrt{m_1^2+\rho^2(1-u^2)+(k/2\pm\gamma\rho u)^2}.
\end{equation}
The energy constraint $H(\rho)=E_1(\rho)+E_2(\rho)-\omega_g=0$ has its positive root at $\rho=p_*$. At this root,
\begin{equation}
 H'(p_*)=\frac{\omega_g p_*}{E_1E_2}>0,\qquad
 E_1E_2=\frac{\omega_g^2}{4}-\frac{k^2p_*^2u^2}{m_g^2}.
\end{equation}
Using $\delta(H(\rho))=\delta(\rho-p_*)/|H'(p_*)|$ gives
\begin{equation}
  d^3Q \,\delta(E_1 + E_2 - \omega_g) \to \frac{\gamma p_*^2}{H'(p_*)}d\Omega_n = \frac{p_*E_1E_2}{m_g} d\Omega_n \,.
\end{equation}

Choose $\boldsymbol P=P\hat{\boldsymbol z}$ and let $\varphi_k$ describe a common rotation of all internal momenta about $\hat{z}$. Rotational covariance implies that the fully contracted overlap acquires the phase $e^{i(M_G-M_B-M_C)\varphi_k}$ under a common rotation of all internal momenta about $\hat{z}$:
\begin{align*}
  &\mathcal W^{M_GM_BM_C}(\boldsymbol q_B,\boldsymbol q_C,\boldsymbol{k};P\hat{\boldsymbol z}) \\
  &= e^{i(M_G-M_B-M_C)\varphi_k} \mathcal W^{M_GM_BM_C}(\boldsymbol q_B,\boldsymbol q_C,\boldsymbol{k};P\hat{\boldsymbol z})|_{\varphi_k=0}.
\end{align*}
Integrating out the azimuthal angle $\varphi_k$ for $M_G=M_B+M_C$, the amplitude reduces to the four-dimensional integral
\begin{align}
&\mathcal M^{M_GM_BM_C} (P\hat{z}) \nonumber\\
&=i\frac{\alpha_s}{\pi}\frac{\sqrt2}{3}\,2\pi
\int_0^\infty dk\,k^2\int_{-1}^{1}d\mu\int_{-1}^{1}du
\int_0^{2\pi}d\varphi \nonumber\\
&\quad\times\frac{p_*E_1E_2}{2m_g\omega_g}
 \mathcal W^{M_GM_BM_C}(\boldsymbol q_B,\boldsymbol q_C,\boldsymbol{k};P\hat{\boldsymbol z}),\label{eq:four-dimensional-amplitude}
\end{align}
where $\mu=\hat{\boldsymbol{k}}\cdot\hat{\boldsymbol{P}}$. The angle $\varphi$ is the azimuth of $\boldsymbol n$ around $\hat{\boldsymbol k}$, with $d\Omega_n=du\,d\varphi$. At $\varphi_k=0$, the momenta $\boldsymbol{q}_B$, $\boldsymbol{q}_C$ are
\begin{align*}
  \boldsymbol{q}_B &= p_*\bigl[\sqrt{1-u^2}(\cos\varphi\,\boldsymbol{e}_1 + \sin\varphi\,\boldsymbol{e}_2) + \gamma u\hat{\boldsymbol{k}}\bigr] \\
  &\quad - \alpha P\hat{z} + \frac{\boldsymbol{k}}{2}, \\
  \boldsymbol{q}_C &= p_*\bigl[\sqrt{1-u^2}(\cos\varphi\,\boldsymbol{e}_1 + \sin\varphi\,\boldsymbol{e}_2) + \gamma u\hat{\boldsymbol{k}}\bigr] \\
  &\quad - \alpha P\hat{z} - \frac{\boldsymbol{k}}{2},
\end{align*}
where $\hat{\boldsymbol{k}}=(\sqrt{1-\mu^2},0,\mu)$, $\boldsymbol{e}_1=(\mu,0,-\sqrt{1-\mu^2})$ and $\boldsymbol{e}_2=(0,1,0)$.

\bibliography{docbib}

@article{Eshraim:2012jv,
    author = "Eshraim, Walaa I. and Janowski, Stanislaus and Giacosa, Francesco and Rischke, Dirk H.",
    title = "{Decay of the pseudoscalar glueball into scalar and pseudoscalar mesons}",
    eprint = "1208.6474",
    archivePrefix = "arXiv",
    primaryClass = "hep-ph",
    doi = "10.1103/PhysRevD.87.054036",
    journal = "Phys. Rev. D",
    volume = "87",
    number = "5",
    pages = "054036",
    year = "2013"
}

@misc{Tan:2026crv,
    author = "Tan, Wei-Han and Chen, Hua-Xing and Lian, Ding-Kun and Liu, Wen-Ying",
    title = "{The decay properties of two- and three- gluon glueballs}",
    eprint = "2608.11814",
    archivePrefix = "arXiv",
    primaryClass = "hep-ph",
    month = "8",
    year = "2026"
}

@article{Bali:1993fb,
    author = "Bali, G. S. and Schilling, K. and Hulsebos, A. and Irving, A. C. and Michael, Christopher and Stephenson, P. W.",
    collaboration = "UKQCD",
    title = "{A Comprehensive lattice study of SU(3) glueballs}",
    eprint = "hep-lat/9304012",
    archivePrefix = "arXiv",
    reportNumber = "LTH-303, WUB-93-10",
    doi = "10.1016/0370-2693(93)90948-H",
    journal = "Phys. Lett. B",
    volume = "309",
    pages = "378--384",
    year = "1993"
}

@article{Morningstar:1999rf,
    author = "Morningstar, Colin J. and Peardon, Mike J.",
    title = "{The Glueball spectrum from an anisotropic lattice study}",
    eprint = "hep-lat/9901004",
    archivePrefix = "arXiv",
    reportNumber = "UCSD-PTH-98-36, HLRZ-1998-62",
    doi = "10.1103/PhysRevD.60.034509",
    journal = "Phys. Rev. D",
    volume = "60",
    pages = "034509",
    year = "1999"
}

@article{Chen:2005mg,
    author = "Chen, Y. and others",
    title = "{Glueball spectrum and matrix elements on anisotropic lattices}",
    eprint = "hep-lat/0510074",
    archivePrefix = "arXiv",
    reportNumber = "UK-05-09, BIHEP-TH-05-15, JLAB-THY-05-456",
    doi = "10.1103/PhysRevD.73.014516",
    journal = "Phys. Rev. D",
    volume = "73",
    pages = "014516",
    year = "2006"
}

@article{BESIII:2010gmv,
    author = "Ablikim, M. and others",
    collaboration = "BESIII",
    title = "{Confirmation of the $X(1835)$ and observation of the resonances $X(2120)$ and $X(2370)$ in $J/\psi\to \gamma \pi^+\pi^-\eta^\prime$}",
    eprint = "1012.3510",
    archivePrefix = "arXiv",
    primaryClass = "hep-ex",
    doi = "10.1103/PhysRevLett.106.072002",
    journal = "Phys. Rev. Lett.",
    volume = "106",
    pages = "072002",
    year = "2011"
}

@article{BESIII:2019wkp,
    author = "Ablikim, M. and others",
    collaboration = "BESIII",
    title = "{Observation of $X(2370)$ and search for $X(2120)$ in $J/\psi \to \gamma K\bar{K}\eta'$}",
    eprint = "1912.11253",
    archivePrefix = "arXiv",
    primaryClass = "hep-ex",
    doi = "10.1140/epjc/s10052-020-8078-4",
    journal = "Eur. Phys. J. C",
    volume = "80",
    number = "8",
    pages = "746",
    year = "2020"
}

@article{BESIII:2023wfi,
    author = "Ablikim, Medina and others",
    collaboration = "BESIII",
    title = "{Determination of Spin-Parity Quantum Numbers of $X(2370)$ as $0^{-+}$ from $J/\psi \to \gamma K_S^0 K_S^0 \eta'$}",
    eprint = "2312.05324",
    archivePrefix = "arXiv",
    primaryClass = "hep-ex",
    doi = "10.1103/PhysRevLett.132.181901",
    journal = "Phys. Rev. Lett.",
    volume = "132",
    number = "18",
    pages = "181901",
    year = "2024"
}

@article{BESIII:2026rzt,
    author = "Ablikim, Medina and others",
    collaboration = "BESIII",
    title = "{Observation of the $X(2370)$ in $J/\psi \to \gamma K_S^0 K_S^0 \pi^0$ and $J/\psi \to \gamma \pi^0 \pi^0 \eta$}",
    eprint = "2605.26495",
    archivePrefix = "arXiv",
    primaryClass = "hep-ex",
    doi = "10.1088/1674-1137/ae8acd",
    journal = "Chin. Phys. C",
    volume = "50",
    pages = "10",
    year = "2026"
}

@article{BESIII:2026mvn,
    author = "Ablikim, Medina and others",
    collaboration = "BESIII",
    title = "{Lightest $0^{-+}$ Glueball as Dominant Constituent of $X(2370)$}",
    journal = "",
    eprint = "2607.20366",
    archivePrefix = "arXiv",
    primaryClass = "hep-ex",
    month = "7",
    year = "2026"
}

@article{Lipkin:1981ak,
    author = "Lipkin, Harry J.",
    title = "{GLUEBALLS versus QUARKONIUM: FLAVOR SYMMETRY SIGNATURES}",
    reportNumber = "ANL-HEP-PR-81-35",
    doi = "10.1016/0370-2693(82)90445-2",
    journal = "Phys. Lett. B",
    volume = "109",
    pages = "326--330",
    year = "1982"
}

@article{Lipkin:1981uc,
    author = "Lipkin, Harry J.",
    title = "{The $E$ Is Not a Glue Ball: But Flavor Symmetry Shows How to Find Them}",
    reportNumber = "FERMILAB-PUB-81-066-T, ANL-HEP-PR-81-23",
    doi = "10.1016/0370-2693(81)91092-3",
    journal = "Phys. Lett. B",
    volume = "106",
    pages = "114--118",
    year = "1981"
}

@article{Barnes:1981kq,
    author = "Barnes, Ted and Close, F. E. and Monaghan, S.",
    title = "{Hyperfine Splittings of Bag Model Gluonia}",
    reportNumber = "RL-81-086",
    doi = "10.1016/0550-3213(82)90331-5",
    journal = "Nucl. Phys. B",
    volume = "198",
    pages = "380--406",
    year = "1982"
}

@article{ParticleDataGroup:2024cfk,
    author = "Navas, S. and others",
    collaboration = "Particle Data Group",
    title = "{Review of Particle Physics}",
    journal = "Phys. Rev. D",
    volume = "110",
    pages = "030001",
    year = "2024",
    doi = "10.1103/PhysRevD.110.030001",
    note = "and 2025 update",
    url = "https://pdg.lbl.gov/2025/"
}

@article{Chen:2023ukh,
    author = "Chen, Bing and Luo, Si-Qiang and Liu, Xiang",
    title = "{Constructing the $J^{P(C)}=1^{-(+)}$ light flavor hybrid nonet with the newly observed $\eta_1(1855)$}",
    eprint = "2302.06785",
    archivePrefix = "arXiv",
    primaryClass = "hep-ph",
    doi = "10.1103/PhysRevD.108.054034",
    journal = "Phys. Rev. D",
    volume = "108",
    number = "5",
    pages = "054034",
    year = "2023",
    note = "[Erratum: Phys.Rev.D 113, 099903 (2026)]"
}

@article{Amsler:1995tu,
    author = "Amsler, Claude and Close, Frank E.",
    title = "{Evidence for a scalar glueball}",
    eprint = "hep-ph/9505219",
    archivePrefix = "arXiv",
    reportNumber = "RAL-95-036",
    doi = "10.1016/0370-2693(95)00579-A",
    journal = "Phys. Lett. B",
    volume = "353",
    pages = "385--390",
    year = "1995"
}

@article{Amsler:1995td,
    author = "Amsler, Claude and Close, Frank E.",
    title = "{Is $f_0(1500)$ a scalar glueball?}",
    eprint = "hep-ph/9507326",
    archivePrefix = "arXiv",
    reportNumber = "RAL-TR-95-003",
    doi = "10.1103/PhysRevD.53.295",
    journal = "Phys. Rev. D",
    volume = "53",
    pages = "295--311",
    year = "1996"
}

@article{Close:1996sv,
    author = "Close, Frank E.",
    editor = "Koch, H. and Kunze, M. and Peters, K.",
    title = "{The Current picture of glueballs}",
    eprint = "hep-ph/9610426",
    archivePrefix = "arXiv",
    reportNumber = "RAL-96-085",
    doi = "10.1016/S0920-5632(97)00283-1",
    journal = "Nucl. Phys. B Proc. Suppl.",
    volume = "56",
    pages = "248--255",
    year = "1997"
}

@article{Sexton:1995kd,
    author = "Sexton, J. and Vaccarino, A. and Weingarten, D.",
    title = "{Numerical evidence for the observation of a scalar glueball}",
    eprint = "hep-lat/9510022",
    archivePrefix = "arXiv",
    reportNumber = "IBM-HET-95-2",
    doi = "10.1103/PhysRevLett.75.4563",
    journal = "Phys. Rev. Lett.",
    volume = "75",
    pages = "4563--4566",
    year = "1995"
}

@article{Cheng:2015iaa,
    author = "Cheng, Hai-Yang and Chua, Chun-Khiang and Liu, Keh-Fei",
    title = "{Revisiting Scalar Glueballs}",
    eprint = "1503.06827",
    archivePrefix = "arXiv",
    primaryClass = "hep-ph",
    doi = "10.1103/PhysRevD.92.094006",
    journal = "Phys. Rev. D",
    volume = "92",
    number = "9",
    pages = "094006",
    year = "2015"
}

@misc{Ben:2026afy,
    author = "Ben, Di and Yang, Li-Ke and Zou, Bing-Song",
    title = "{On the Nature of $X(2370)$}",
    eprint = "2609.01342",
    archivePrefix = "arXiv",
    primaryClass = "hep-ph",
    month = "9",
    year = "2026"
}

@article{Dong:2026smv,
    author = {Dong, Xiang-Kun and Ji, Teng and K{\"u}{\ss}ner, Meike and Mei{\ss}ner, Ulf-G.},
    title = "{Reassessing the $X(2370)$ in $J/\psi \to \gamma K_S^0 K_S^0 \pi^0$ beyond the one-dimensional mass projections}",
    eprint = "2610.11937",
    archivePrefix = "arXiv",
    primaryClass = "hep-ph",
    doi = "10.1016/j.physletb.2026.141182",
    journal = "Phys. Lett. B",
    volume = "884",
    pages = "141182",
    year = "2027"
}

@misc{Peng:2026yol,
    author = "Peng, Tian-Cai and Liu, Xiang",
    title = "{$X(2370)$ without exceptionalism from reanalyzing $J/\psi\to \gamma+ 3P$ data}",
    eprint = "2611.24372",
    archivePrefix = "arXiv",
    primaryClass = "hep-ph",
    month = "11",
    year = "2026"
}

@article{Strohmeier-Presicek:1999tzm,
    author = "Strohmeier-Presicek, M. and Gutsche, T. and Vinh Mau, R. and Faessler, Amand",
    title = "{Glueball quarkonia content and decay of scalar - isoscalar mesons}",
    eprint = "hep-ph/9904461",
    archivePrefix = "arXiv",
    doi = "10.1103/PhysRevD.60.054010",
    journal = "Phys. Rev. D",
    volume = "60",
    pages = "054010",
    year = "1999"
}

@article{Gregory:2012hu,
    author = "Gregory, E. and Irving, A. and Lucini, B. and McNeile, C. and Rago, A. and Richards, C. and Rinaldi, E.",
    title = "{Towards the glueball spectrum from unquenched lattice QCD}",
    eprint = "1208.1858",
    archivePrefix = "arXiv",
    primaryClass = "hep-lat",
    doi = "10.1007/JHEP10(2012)170",
    journal = "JHEP",
    volume = "10",
    number = "10",
    pages = "170",
    year = "2012"
}

@article{Landau:1948kw,
    author = "Landau, L. D.",
    title = "{On the angular momentum of a system of two photons}",
    doi = "10.1016/B978-0-08-010586-4.50070-5",
    journal = "Dokl. Akad. Nauk SSSR",
    volume = "60",
    number = "2",
    pages = "207--209",
    year = "1948"
}

@article{Yang:1950rg,
    author = "Yang, Chen-Ning",
    title = "{Selection Rules for the Dematerialization of a Particle Into Two Photons}",
    doi = "10.1103/PhysRev.77.242",
    journal = "Phys. Rev.",
    volume = "77",
    pages = "242--245",
    year = "1950"
}

@article{Barnes:1981ac,
    author = "Barnes, Ted",
    title = "{A Transverse Gluonium Potential Model With Breit-Fermi Hyperfine Effects}",
    reportNumber = "RL-81-017-REV, RL-81-017",
    doi = "10.1007/BF01549736",
    journal = "Z. Phys. C",
    volume = "10",
    pages = "275",
    year = "1981"
}

@article{Cornwall:1982zn,
    author = "Cornwall, J. M. and Soni, A.",
    title = "{Glueballs as Bound States of Massive Gluons}",
    reportNumber = "UCLA-82-TEP-3, NSF-ITP-82-61",
    doi = "10.1016/0370-2693(83)90481-1",
    journal = "Phys. Lett. B",
    volume = "120",
    pages = "431",
    year = "1983"
}

@article{Szczepaniak:1995cw,
    author = "Szczepaniak, Adam and Swanson, Eric S. and Ji, Chueng-Ryong and Cotanch, Stephen R.",
    title = "{Glueball spectroscopy in a relativistic many body approach to hadron structure}",
    eprint = "hep-ph/9511422",
    archivePrefix = "arXiv",
    doi = "10.1103/PhysRevLett.76.2011",
    journal = "Phys. Rev. Lett.",
    volume = "76",
    pages = "2011--2014",
    year = "1996"
}

@article{Brau:2004xw,
    author = "Brau, Fabian and Semay, Claude",
    title = "{Semirelativistic potential model for glueball states}",
    eprint = "hep-ph/0412173",
    archivePrefix = "arXiv",
    doi = "10.1103/PhysRevD.70.014017",
    journal = "Phys. Rev. D",
    volume = "70",
    pages = "014017",
    year = "2004"
}

@article{Szczepaniak:2003mr,
    author = "Szczepaniak, Adam P. and Swanson, Eric S.",
    title = "{The Low lying glueball spectrum}",
    eprint = "hep-ph/0308268",
    archivePrefix = "arXiv",
    reportNumber = "JLAB-THY-03-238",
    doi = "10.1016/j.physletb.2003.10.008",
    journal = "Phys. Lett. B",
    volume = "577",
    pages = "61--66",
    year = "2003"
}

@article{Mathieu:2008bf,
    author = "Mathieu, Vincent and Buisseret, Fabien and Semay, Claude",
    title = "{Gluons in glueballs: Spin or helicity?}",
    eprint = "0802.0088",
    archivePrefix = "arXiv",
    primaryClass = "hep-ph",
    doi = "10.1103/PhysRevD.77.114022",
    journal = "Phys. Rev. D",
    volume = "77",
    pages = "114022",
    year = "2008"
}

@article{Cheng:2011pb,
    author = "Cheng, Hai-Yang",
    title = "{Revisiting Axial-Vector Meson Mixing}",
    eprint = "1110.2249",
    archivePrefix = "arXiv",
    primaryClass = "hep-ph",
    doi = "10.1016/j.physletb.2011.12.013",
    journal = "Phys. Lett. B",
    volume = "707",
    pages = "116--120",
    year = "2012"
}

@article{Vereijken:2023jor,
    author = "Vereijken, Arthur and Jafarzade, Shahriyar and Piotrowska, Milena and Giacosa, Francesco",
    title = "{Is $f_2(1950)$ the tensor glueball?}",
    eprint = "2304.05225",
    archivePrefix = "arXiv",
    primaryClass = "hep-ph",
    doi = "10.1103/PhysRevD.108.014023",
    journal = "Phys. Rev. D",
    volume = "108",
    number = "1",
    pages = "014023",
    year = "2023"
}

\end{document}